\pdfoutput=1
\documentclass[
  aps,
  prl,
  reprint,
  superscriptaddress,
  floatfix,
  bibnotes,
  longbibliography
]{revtex4-2}

\usepackage[T1]{fontenc}
\usepackage{amsmath,amssymb,bm}
\usepackage{lmodern}
\usepackage{dsfont}
\usepackage{graphicx}
\usepackage{booktabs}
\usepackage{array}
\usepackage{xcolor}
\usepackage{microtype}
\usepackage[pass]{geometry}
\definecolor{linkblue}{RGB}{28,78,148}
\usepackage[colorlinks=true,allcolors=linkblue]{hyperref}
\AtBeginDocument{\renewcommand{\bibfield}[2]{#2\ignorespaces}}


\graphicspath{{figures/}}

\begin{document}

\title{Simulating quantum processors at both extremes of Feynman path spreading}

\author{Hao Zhang}
 \email{hao.zhang.quantum@gmail.com}
 \affiliation{Department of Physics, University of Wisconsin -- Madison, Madison, WI 53706, USA}
\author{Matthew Otten}
 \email{mjotten@wisc.edu}
 \affiliation{Department of Physics, University of Wisconsin -- Madison, Madison, WI 53706, USA}
 \affiliation{Department of Chemistry, University of Wisconsin -- Madison, Madison, WI 53706, USA}

\begin{abstract}
A quantum system evolves along all possible paths at once, as Feynman showed, and because their number grows exponentially, quantum processors with several tens of qubits can already simulate quantum dynamics beyond the reach of exact classical computation. Yet what an experiment measures is the expectation value of an observable, and most of this value is carried by only part of the paths. We introduce PathTube, which calculates it by choosing a tube that captures the important paths. PathTube works in a basis that moves along with the system, which removes the spreading of paths that a fixed basis creates. For interacting electrons on a lattice, the paths then concentrate, and PathTube follows the few paths that matter most. For circuits that scramble quantum information, they remain widely spread, and PathTube keeps a random selection, so that the errors largely average out. In cases with exact values, PathTube is more accurate than established classical methods with the same number of parameters, often by more than an order of magnitude. It also surpasses the accuracy of Google's Willow quantum processor in two very different recent experiments. For electrons simulated on 72 qubits, it follows the exact magnetization more closely than the processor does. For information scrambled across 65 qubits, where exact values are unavailable, its agreement with the processor implies a signal-to-noise ratio of about $3.7$ or higher, given an estimated $2$ to $3$ for the processor and independent errors. Both experiments, at opposite extremes of path spreading, are thus within classical reach.
\end{abstract}

\maketitle

\section{Introduction}

Feynman proposed quantum computers to simulate quantum dynamics~\cite{feynmanSimulating1982}, and his sum over paths, conceived decades earlier, shows why such machines can outperform classical computers. A quantum system evolves along all possible paths at once, and their interference determines the measured value~\cite{dirac1933,feynman1948,feynmanHibbs}. A classical computer must account for them all, and in interacting many-body systems the paths spread over exponentially many configurations as time grows. Quantum processors are therefore expected to show an advantage first in real-time dynamics~\cite{daleyAdvantage2022}, which underlies phenomena from transport in strange metals~\cite{phillipsStrangeMetals2022,brownBadMetal2019} and transient superconductivity induced by light pulses~\cite{faustiLightSC2011,delatorreNonthermal2021} to thermalization~\cite{rigolThermalization2008,trotzkyRelaxation2012,eisertEquilibrium2015} and information scrambling in black holes~\cite{haydenPreskill2007,maldacenaChaos2016}. Over two decades, quantum simulation~\cite{blochRMP2008,polkovnikovRMP2011,georgescuRMP2014} has brought such dynamics into the laboratory, from matter-wave revivals~\cite{greinerRevival2002} and a quantum Newton's cradle~\cite{kinoshitaCradle2006} to light-cone spreading~\cite{cheneauLightCone2012}, many-body localization~\cite{schreiberMBL2015} and time crystals~\cite{miTimeCrystal2022}. Programmable quantum devices~\cite{bernien51atoms2017,zhang53ions2017,aruteSupremacy2019,zhangCyclicQA2024,zhangSpinGlass2025,zhangSequel2025,zhangCavity2026,zhangDigitalGates2026} have since carried it beyond exact simulation~\cite{kimUtility2023,kingDWave2025,andersenAnalogDigital2025,manovitzCoarsening2025,haghshenasMagnetism2026,darbhaPrethermal2026,fischerChaos2026,geimAnalogDigital2026,precisionFloquet2026} and into gauge theories and topological order~\cite{cochranStrings2025,gonzalezCuadraString2025,willTopological2025,gyawaliDisorderFree2026,deStringBreaking2026,johnNonAbelian2026,tsuiSpinons2026}. Of two recent experiments on Google's Willow processor, one follows the motion of interacting electrons in the two-dimensional Fermi--Hubbard model on 72 qubits~\cite{phasecraft72q}, a model also run on trapped ions~\cite{quantinuum56,helios90}, and the other, the quantum-echo experiment, scrambles information across 65 qubits and measures it through out-of-time-order correlators~\cite{larkinOvchinnikov1969,swingleOTOC2018,miScrambling2021,googleEchoes}. In both, the paths spread too widely to be summed exactly, yet the experiments remain within classical reach if an approximate method comes closer to the exact values than the processor does.

With limited resources, classical methods must compress the dynamics, and two approaches have proved powerful. Tensor networks~\cite{tindallKickedIsing2024,tindallDisordered2026} compress the state, limiting its entanglement through a bond dimension $D$, as in matrix-product states~\cite{vidalTEBD2004,whiteFeiguin2004} evolved by the time-dependent variational principle (TDVP)~\cite{haegemanTDVP2011,haegemanTDVP2016,paeckelTimeEvolution2019}. Operator propagation compresses the observable, limiting the number and length of its Pauli~\cite{sparsePauli,begusicRealTime2025,schusterNoisy2025,angrisaniObservables2025,paulipropagation} or Majorana~\cite{millerMajorana2025,majoranapropagation} strings. These and related methods~\cite{kechedzhiEQV2024,bermejoCCS2026,heoMagicInput2026,ohMagicInput2026} have reproduced experiments once thought beyond classical reach~\cite{panSycamore2022,ohBosonSampling2024,tindallKickedIsing2024,sparsePauli,tindallDisordered2026,mauronCarleo2025,rauschHubbard1D2026,ouyangHubbard1D2026,wangPrethermal2026,xuePooling2026,rudolphMarkovCover2026}.

\begin{figure*}[tp]
\centering
\includegraphics[width=\linewidth]{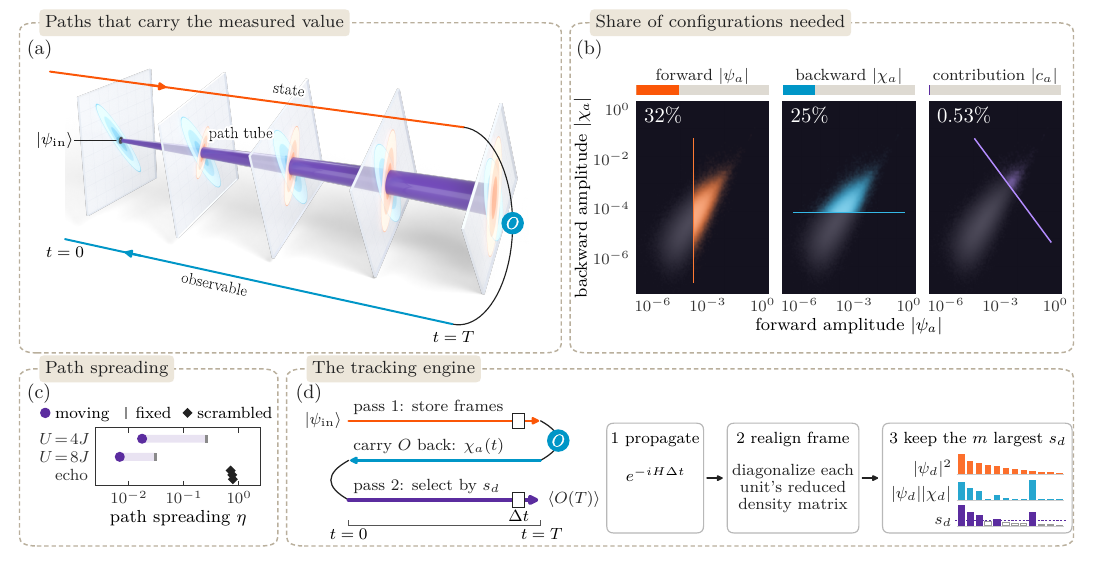}
\caption{\textbf{The measured result of a quantum simulation experiment is carried by a thin tube of configurations.} (a) At each time (plane) the state $\psi_a$ carried forward (orange) and the backward amplitude $\chi_a$ carried back from $T$ (blue) are both large on only a few configurations $a$ (violet), which joined over time form the path tube. (b) Reproducing the measured value takes far fewer configurations than reproducing the state. The $7.3\times10^5$ configurations of a $3\times4$ Hubbard lattice in the moving frame, at the final time $T=1.2/J$ of a quench with hopping $J$ and interaction $U=8J$. Each line keeps those with the largest $|\psi_a|$, $|\chi_a|$ or $|c_a|$. The first two sets leave out a fraction $\delta=3\times10^{-3}$ of the total $|\psi_a|^2$ or $|\chi_a|^2$, and the third, the path tube, gives the staggered magnetization within $\delta$ [Eq.~(\ref{eq:kdelta})]. Brighter color marks more kept configurations. (c) In the moving frame the paths of Hubbard quenches concentrate, and those of echo circuits stay spread. Path spreading $\eta=(\sum_a|\psi_a|)^2/\mathcal{D}$ of the normalized state over $\mathcal{D}$ configurations, for quenches at $t=0.6/J$ and synthetic circuits on 16 to 24 qubits. (d) The tracking engine selects by both amplitudes. Pass 1 stores the frame of every step, the observable is carried back through them, and pass 2 selects by the score $s_d$ [Eq.~(\ref{eq:score})].}
\label{fig:concept}
\end{figure*}

For more complex dynamics, with strong interactions or scrambling, path spreading still limits these methods, because state and observable extend over more components than a fixed budget can capture. Reported classical simulations of many-body observables in the 72-qubit experiment disagree with the processor~\cite{phasecraft72q}, and the quantum-echo circuits lie beyond tensor networks contracted by belief propagation~\cite{bermejoTNBP2026}. The quantity of interest, however, is neither the state nor the operator but an expectation value, so we introduce a new compression tailored to this value, for which only some paths matter. In the path-integral picture, the value is built up along closed paths in time, from the initial state to the measurement and back~\cite{schwinger1961,keldysh1965,kamenevBook2023}, and the paths that carry most of it form what we call the path tube [Fig.~\ref{fig:concept}(a)]. A simulation that gets these paths right gives an accurate value even if it misses most of the others, but this becomes harder as the paths spread more widely. The right strategy depends on where the spreading comes from. A path is a sequence of configurations, which are defined by a basis. The best basis, in which the paths are most concentrated, changes as the system evolves, so part of the spreading comes from keeping the basis fixed. A free electron, for example, spreads over many configurations of the lattice basis as it hops, yet stays in a single one when the basis moves with it. The rest is intrinsic to the dynamics, as in a scrambling circuit, and no moving basis removes it. Dynamics thus range between two opposite extremes, one where the paths concentrate on few configurations once the basis moves, and one where they remain widely spread [Fig.~\ref{fig:concept}(c)].

To treat both extremes, we introduce PathTube, which calculates expectation values in quantum dynamics by choosing a tube that captures the important paths. Its main part is the evolution kernel, which propagates the quantum state in real time and moves the basis along with it, rotating the single-particle orbitals or local many-body states from which the configurations are built. The moving basis absorbs the spreading of a fixed one, so that the state extends over fewer configurations. Within a fixed budget, two compression engines then select the paths that form the tube. Where the state concentrates on few configurations, a tracking engine follows the most important paths, and where it remains widely spread, an averaging engine keeps paths at random, so that the errors largely average out. We test PathTube on one recent experiment at each extreme. For the 72-qubit Fermi--Hubbard experiment~\cite{phasecraft72q}, at the first extreme, PathTube follows the exact magnetization more closely than the processor does, and in other cases with exact values it is more accurate than TDVP and operator propagation at equal parameter count, often by more than an order of magnitude. For the 65-qubit quantum-echo experiment~\cite{googleEchoes}, at the second extreme, PathTube reaches a higher signal-to-noise ratio than the processor, about $3.7$ or higher given the experimental estimate of $2$ to $3$ for the processor. Because exact values are unavailable, we infer this from how closely the two agree, assuming that their errors are independent. We also obtain a lower bound of $2.3$ on the signal-to-noise ratio of the processor, consistent with the experimental estimate. In both experiments PathTube thus comes closer to the exact values than the processor does, which brings them, at opposite extremes of path spreading, within classical reach.

\section{Main idea}

\subsection{Motivation}

By evolving in time, a quantum processor can build up a state of great complexity, with weight on exponentially many configurations, and it is this complexity that places the experiment beyond the reach of exact simulation. Yet what the experiment reads out of such a state is a single number, the expectation value of an observable at the final time, and only the configurations that lead to the observable contribute to it. For an initial state $|\psi_{\rm in}\rangle$ evolved for a time $T$ under a Hamiltonian $H$, with $U(T)=e^{-iHT}$, the expectation value of an observable $O$ measured at $T$,
\begin{equation}
\langle O(T)\rangle = \langle\psi_{\rm in}|\,U^\dagger(T)\,O\,U(T)\,|\psi_{\rm in}\rangle ,
\label{eq:contour}
\end{equation}
is a closed path in time, which runs forward to $T$, turns around where the observable acts, and returns to the initial state. Cutting it at an intermediate time $t$, $U(T)=U(T,t)\,U(t)$ with $U(T,t)=e^{-iH(T-t)}$, and inserting a complete set of many-body configurations $|a\rangle$, for instance Slater determinants, gives
\begin{align}
\langle O(T)\rangle&=\sum_a\langle\psi_{\rm in}|U^\dagger(T)\,O\,U(T,t)|a\rangle\,\langle a|U(t)|\psi_{\rm in}\rangle\nonumber\\
&=\sum_a\chi_a^*(t)\,\psi_a(t) .
\label{eq:cut}
\end{align}
The forward amplitude $\psi_a(t)=\langle a|U(t)|\psi_{\rm in}\rangle$ is the amplitude with which the initial state reaches $a$, and the backward amplitude $\chi_a(t)=\langle a|U^\dagger(T,t)\,O\,U(T)|\psi_{\rm in}\rangle$ is the amplitude with which the observable, carried back to $t$, reaches $a$. Because the left-hand side is real, each configuration contributes
\begin{equation}
c_a(t)=\mathrm{Re}\,\chi_a^*(t)\,\psi_a(t),\qquad \langle O(T)\rangle=\sum_a c_a(t),
\label{eq:slice}
\end{equation}
exactly at every $t$. This contribution is large only where both amplitudes are large, and the configurations that carry it form the cross-section of the path tube at time $t$ [Fig.~\ref{fig:concept}(a)]. Its width $K_\delta(t)$ is the smallest number of them, taken in order of decreasing $|c_a(t)|$, that reproduces the measured value within $\delta$,
\begin{equation}
\Big|\langle O(T)\rangle-\sum_{a\in\mathcal{A}_K}c_a(t)\Big|<\delta\qquad\text{for all }K\ge K_\delta(t),
\label{eq:kdelta}
\end{equation}
with $\mathcal{A}_K$ the first $K$ of them.

A simulation keeps only a limited number of configurations, its budget, and what matters is how far the resulting error moves the measured value. An error $|\delta\psi\rangle$ made at time $t$, which turns the exact state $|\psi(t)\rangle$ into $|\psi(t)\rangle-|\delta\psi\rangle$, changes the measured value by
\begin{equation}
\Delta\langle O(T)\rangle=-2\,\mathrm{Re}\sum_a\chi_a^*\,\delta\psi_a+\langle\delta\psi|O_t|\delta\psi\rangle ,
\label{eq:error}
\end{equation}
where $O_t=U^\dagger(T,t)\,O\,U(T,t)$ is the observable carried back to $t$. Some error is unavoidable on a limited budget, so the question is where it does the least harm. Leaving out a configuration $a$ makes $\delta\psi_a=\psi_a$, and the first term changes the measured value by $-2c_a$, so leaving out configurations with small $c_a$, those off the path tube, causes little error. The second term is bounded by $\lVert O\rVert\,\langle\delta\psi|\delta\psi\rangle$, with $\lVert O\rVert$ the largest absolute eigenvalue of $O$, and is small when the left-out probability $\langle\delta\psi|\delta\psi\rangle$ is small. How the two terms can be suppressed depends on how widely the paths spread. At one extreme they concentrate on few configurations, and a budget that holds these makes both terms small. At the other they spread evenly over exponentially many, and any budget leaves out most of the probability. The error is then large, but it can be made to cancel on average by choosing at random which configurations to keep. Each configuration $a$ is kept with a probability $p_a$, and its amplitude is raised to $\psi_a/p_a$ when it is kept. Averaged over the random choices, denoted by a bar, its amplitude is $p_a\,(\psi_a/p_a)+(1-p_a)\,0=\psi_a$, the exact one, so the error averages to zero, $\overline{\delta\psi_a}=0$. The first term is linear in the error and therefore averages to zero as well. The second term contains the same error twice, and the product of an error with itself does not average to zero. We can, however, compute two copies of the state, A and B, each with its own random choices, and use one as the bra and the other as the ket~\cite{overyReplica2014}. Their errors $\delta\psi_A$ and $\delta\psi_B$ are independent, so the average of the product is the product of the averages, and the second term averages to zero as well,
\begin{equation}
\overline{\langle\delta\psi_A|O_t|\delta\psi_B\rangle}=\overline{\langle\delta\psi_A|}\,O_t\,\overline{|\delta\psi_B\rangle}=0 .
\label{eq:twocopy}
\end{equation}

The core idea of PathTube is therefore to select the paths that carry most of the measured value and to suppress the error of those it leaves out, by holding the few dominant configurations where the paths concentrate and by averaging over independent random choices where they spread.

The two processor experiments we simulate, very different in their physics, correspond to exactly these two extremes [Fig.~\ref{fig:concept}(c)]. At the concentrated extreme are quenches of the Fermi--Hubbard model~\cite{phasecraft72q}. On fixed sites their paths spread widely, but much of this spread comes from the coordinates in which the configurations are written, and PathTube lets the coordinates move with the electrons. In this moving frame the paths concentrate, and reproducing the measured value takes far fewer configurations than reproducing the state itself [Fig.~\ref{fig:concept}(b)], so that holding the dominant ones keeps the error small. At the spread extreme are the echo circuits~\cite{googleEchoes}, where the dynamics itself scrambles the paths, so that they stay spread in the moving frame as well, and the error is instead averaged to zero. PathTube treats these two kinds of spread accordingly, removing the one that the coordinates create and averaging over the one that the dynamics creates.

\subsection{The PathTube algorithm}

PathTube carries out this idea with one evolution kernel and two compression engines. The kernel evolves the state for both engines. Its coordinates are the basis in which the configurations are written, for electrons single-particle orbitals or many-body states of a few sites. They move with the dynamics, which removes the spread that a fixed basis creates. As the evolution adds configurations, the engines, one for each extreme, decide which of them to keep within a fixed budget. Where the paths concentrate, the tracking engine follows them and keeps at every step the configurations that matter most to the state and to the measured value. Where they remain spread, the averaging engine makes random choices and averages over them. It keeps configurations at random in two independent copies of the state, so that the error averages to zero, and on the largest circuits it first replaces the qubits that affect the observable least by random signs.

A free electron shows how the kernel moves the basis. It spreads over more and more sites as it hops, yet in an orbital that moves with it the electron remains a single configuration, and a Slater determinant of noninteracting electrons likewise remains a single one~\cite{thoulessTheorem}. Interactions add paths, and at strong coupling they bind neighboring electrons into singlets and holon--doublon pairs (an empty and a doubly occupied site), which take several configurations whatever the orbitals. The kernel therefore takes its basis from the state itself. After every step it diagonalizes reduced density matrices of the state for a unit chosen to suit the problem, an orbital or a block of sites, and their eigenvectors become the new basis, the moving frame (Methods). In the orbital unit they are natural orbitals~\cite{lowdin1955}, which a configuration occupies. In the plaquette unit they are many-body states of the block, here $2\times2$ sites~\cite{abrahamTPSCI2020}, whose products are the configurations. A singlet or a holon--doublon pair inside the block can then be a single basis state, and takes one configuration instead of several. On the echo circuits the state stored in a qubit plays the role of the electron, and the qubit that of the site or orbital that holds it. The SWAP in every two-qubit gate passes the state on to another qubit, so it travels across the processor like a hopping electron, along a path fixed by the circuit, which we call its worldline, and we choose the frame that moves with the state.

Even in the moving frame every step of the kernel adds new configurations, and their number soon exceeds what can be stored. Where the paths concentrate, the tracking engine selects among them after each step, keeping the $m$ configurations $d$ of largest score [Fig.~\ref{fig:concept}(d)],
\begin{equation}
s_d=w\,\frac{|\psi_d|\,|\chi_d|}{\sum_{d'}|\psi_{d'}|\,|\chi_{d'}|}+\frac{|\psi_d|^2}{\sum_{d'}|\psi_{d'}|^2} .
\label{eq:score}
\end{equation}
The two parts of the score control the two terms of Eq.~(\ref{eq:error}). The first, with weight $w$, keeps the configurations that matter to the measured value, whose contribution $c_d$ has a large bound $|\psi_d||\chi_d|$, so that the error stays off the path tube and the first term is small. The second, the share of $d$ in the probability, keeps those that matter to the state, so that the left-out probability, and with it the second term, stays small. When the configurations that carry the observable have large amplitude, as for the staggered magnetization, the second part suffices and we use $w=0$. Otherwise the first part is needed as well, and we use $w=3$. This part contains the backward amplitudes $\chi_d$, which start from the final state, so the engine runs twice. A first pass with $w=0$ reaches the final state and stores the moving basis of every step. The observable is then carried back through the stored bases, and a second pass selects by both parts.

Where the paths remain spread, the amplitudes no longer single out the configurations that matter, and always dropping the smallest would bias the measured value. The averaging engine therefore decides at random, keeping each configuration $a$ with a probability $p_a$ and raising its amplitude to $\psi_a/p_a$ when it is kept. We use $p_a=\min(1,|\psi_a|/\lambda)$~\cite{limWeareFRI2017,rudolphRandomizedPropagation2026}, so amplitudes above the threshold $\lambda$ are always kept and smaller ones with a probability in proportion to their size, and we set $\lambda$ so that about $m$ configurations are kept. The engine does so independently in two copies of the state, $\Psi_A$ and $\Psi_B$, one serving as the forward amplitudes and the other, times $O_t$, as the backward ones [Fig.~\ref{fig:echo}(b)], and the result is exact on average, $\overline{\langle\Psi_A|O_t|\Psi_B\rangle}=\langle\psi|O_t|\psi\rangle$ [Eq.~(\ref{eq:twocopy})]. In practice we compute a single pair of copies rather than average over many. The errors of the two copies are random vectors, and where the paths spread evenly over exponentially many configurations two such vectors hardly overlap, so the error left in the measured value is small. The same idea applies to whole qubits, and each qubit replaced by random choices halves the number of configurations, which brings the largest circuits within reach. On the echo circuits a gate couples two qubits $j$ and $k$ only through their Pauli $Z$, as the phase $e^{i\theta Z_jZ_k}$, and where the paths spread evenly $Z_j$ takes the values $\pm1$ with equal probability. The engine therefore keeps the qubits that affect the observable most, which the layout of the gates reveals, and gives each other qubit $j$ a random sign $z_j=\pm1$ in place of $Z_j$, so that the gate becomes $e^{i\theta z_jZ_k}$ and acts on the kept qubit $k$ alone. The kept qubits thus still feel the replaced ones through these phases, which are averaged over the signs, and the quantum correlations left out are restored as more qubits are kept (Methods).

\section{Main results}
\subsection{Benchmarks against classical methods}

\begin{figure*}[tp]
\centering
\includegraphics[width=\linewidth]{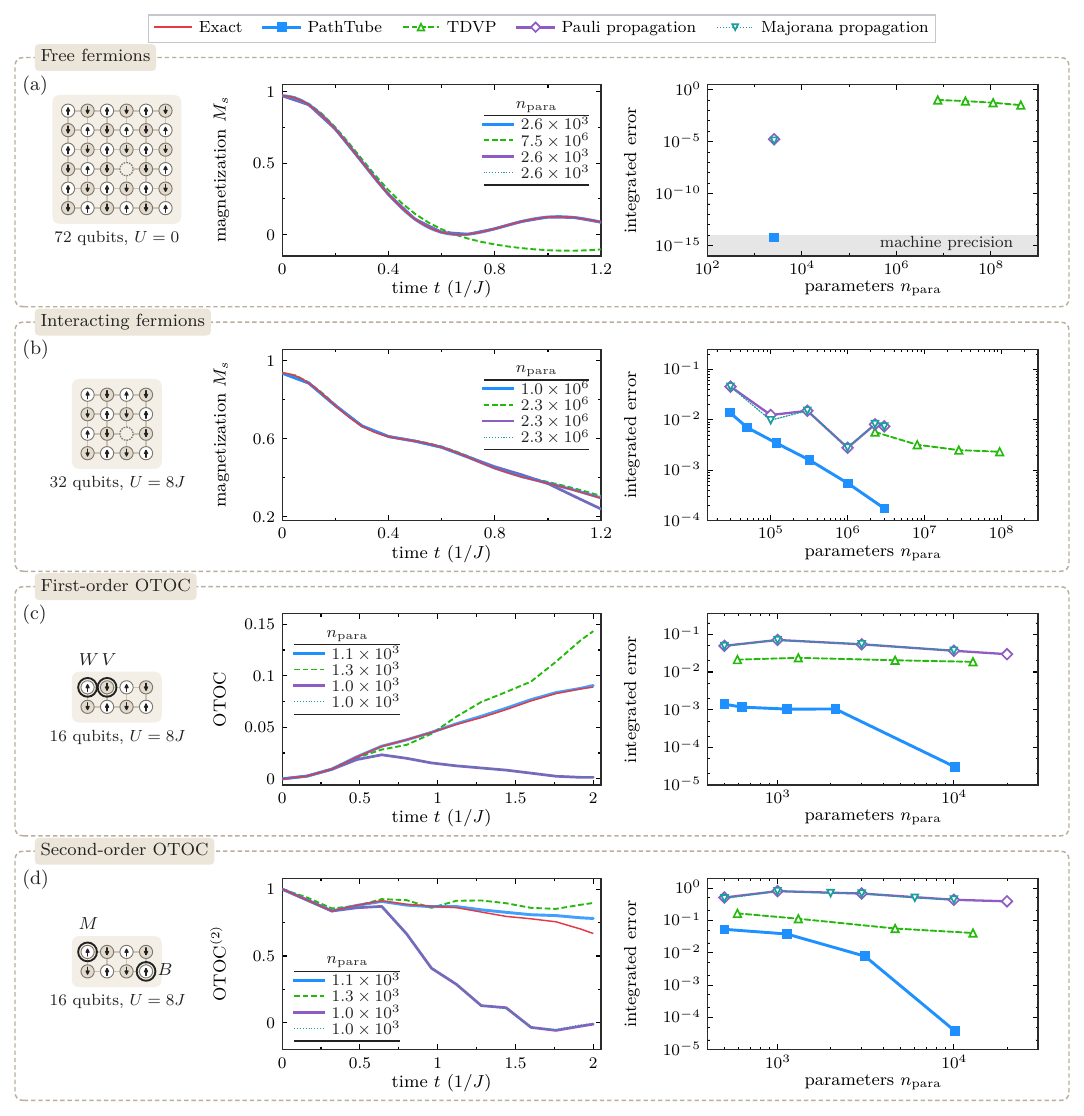}
\caption{\textbf{PathTube is more accurate than TDVP and operator propagation at equal parameter count.} PathTube has the smallest error at every budget in all four panels. Fermi--Hubbard quenches from a N\'eel state, with a hole in (a, b). Right, integrated error $\int_0^T|O-O_{\rm exact}|\,dt$ of observable $O$ against the parameter count $n_{\rm para}$. (a) Without interactions a single determinant gives the staggered magnetization $M_s$ exactly. (b) With interactions the error of PathTube (plaquette units) keeps falling where TDVP saturates. (c) More than ten times smaller errors for the first-order out-of-time-order correlator (OTOC) of $W,V=S^z$ (circles). (d) The lead widens with the budget for the second-order correlator (OTOC$^{(2)}$) of the quantum-echo protocol, $B=M=2S^z$ on opposite corners.}
\label{fig:classical}
\end{figure*}

To see what is gained by aiming at the measured value, we compare PathTube with TDVP, which compresses the state, and with Pauli and Majorana propagation, which compress the operator, on four quenches with exact reference values (Fig.~\ref{fig:classical}), and find PathTube the most accurate in all four at equal parameter count. In the simplest one, a quench of noninteracting fermions from a N\'eel state with one hole, all the spread comes from the coordinates. The moving frame reduces it to one path, and PathTube with a single determinant is exact to machine precision on lattices up to $6\times6$ [Fig.~\ref{fig:classical}(a)]. Operator propagation is also nearly exact here, because noninteracting dynamics keeps quadratic operators quadratic. TDVP works in the fixed site basis, where the same quench builds volume-law entanglement, and still deviates visibly with hundreds of millions of parameters [Fig.~\ref{fig:device}(c)].

Interactions add paths in any frame, and what matters is then how fast the error falls with the budget. For the same initial state on a $4\times4$ lattice, with hopping $J$ and on-site interaction $U=8J$, the error of PathTube with plaquette units keeps falling and ends more than ten times below that of TDVP, which has saturated even with far more parameters [Fig.~\ref{fig:classical}(b)].

Out-of-time-order correlators, built from Heisenberg-evolved operators, are a stricter test, since they favor operator propagation. Starting from the N\'eel state $|\psi_{\rm in}\rangle$ of a half-filled $2\times4$ lattice at $U=8J$, we follow the first-order one, $\|[W(t),V]\,|\psi_{\rm in}\rangle\|^2$, with $W(t)=e^{iHt}We^{-iHt}$ and $W$ and $V$ spin operators on neighboring sites [Fig.~\ref{fig:classical}(c)]. With a thousand strings, Pauli and Majorana propagation~\cite{majoranapropagation} deviate from the exact correlator early in the evolution, whereas PathTube, with a thousand determinants selected by both parts of the score, has an integrated error tens of times smaller. The second-order correlator, measured in the quantum-echo experiment~\cite{googleEchoes}, takes the state forward and back twice and is harder [Fig.~\ref{fig:classical}(d)]. Even here PathTube with a thousand parameters is about three times more accurate than TDVP, the best of the other methods, and its advantage widens as the number of parameters grows further.

The advantage arises because TDVP compresses the forward amplitude of Fig.~\ref{fig:concept}(a) and operator propagation compresses the backward one, whereas PathTube aims at the few configurations on which both are large.

\subsection{Comparison with a 72-qubit quantum processor}

\begin{figure*}[tp]
\centering
\includegraphics[width=\linewidth]{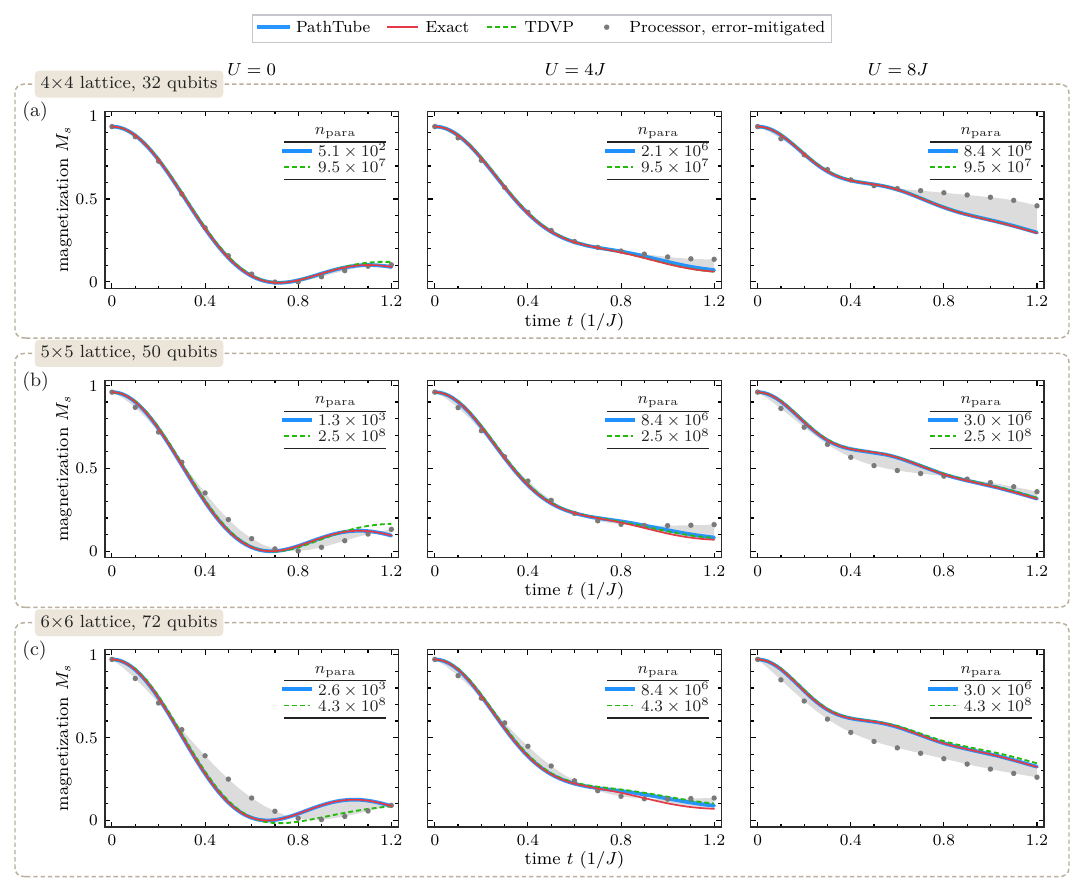}
\caption{\textbf{PathTube follows the exact magnetization in the 72-qubit experiment, from which the processor deviates.} Shading marks the error of the processor after the quench of Fig.~\ref{fig:classical}(a, b). (a) On $4\times4$ PathTube and TDVP both follow the exact curve with interactions, while at $U=8J$ the processor ends well above it. (b, c) On the larger lattices PathTube stays close to the exact curve, and the error of the processor is largest on $6\times6$, already without interactions. With interactions both curves are assembled there from windows (Methods), and $n_{\rm para}$ is that of one window. TDVP and processor data are from Ref.~\cite{phasecraft72q}.}
\label{fig:device}
\end{figure*}

To test PathTube on a real experiment and to learn how far the processor is from the exact dynamics, we simulate the 72-qubit Fermi--Hubbard experiment~\cite{phasecraft72q}. It evolved a N\'eel state with one hole on $4\times4$, $5\times5$ and $6\times6$ lattices at $U=0$, $4J$ and $8J$ and reported the error-mitigated staggered magnetization. PathTube reaches the final time $T=1.2/J$ in all nine cases (Fig.~\ref{fig:device}). At $U=0$ a single determinant is exact, so the gap to the measured values is the processor's error, which on $6\times6$ exceeds a tenth of the initial magnetization midway through the evolution. With interactions the $4\times4$ lattice can still be evolved exactly (Methods), and PathTube and TDVP both follow the exact curve, whereas at $U=8J$ the processor drifts well above it at late times [Fig.~\ref{fig:device}(a)].

With interactions the larger lattices cannot be evolved exactly as a whole, but exact values can be assembled from windows. Within $T$ the magnetization of a site is set by its backward light cone, the few lattice spacings around it that can affect it~\cite{liebRobinson1972}. We therefore evolve every rectangular window of up to $4\times4$ sites, or $4\times5$ at $U=4J$, exactly and combine them in a linked-cluster expansion~\cite{rigolNLCE2006,rigolQuench2014,mallayyaQuench2018,ganNLCE2020}, in which each window adds what its smaller windows miss. The sum is converged to a few thousandths up to $T$ (Methods) and gives the exact curves of Fig.~\ref{fig:device}(b, c). PathTube uses the same expansion with a few percent of the configurations in the largest windows. At $U=8J$ it nearly coincides with the exact curves, on $6\times6$ about ten times closer than TDVP with tens of times fewer parameters in all windows together, and at $U=4J$ the two are comparable. On both lattices PathTube and TDVP stay closer to the exact curves than the processor does, which shows that the gap between the experiment and the classical simulations comes mainly from the processor.

A harder test is the Wilson lines of the same experiment, string observables on which the reported classical simulations and the processor disagree at later times~\cite{phasecraft72q}. The Wilson line $V_{hd}(M)$ sums the nearest-neighbor spin correlations along a shortest path between a holon and a doublon at Manhattan distance $M$, and so depends on holon--doublon configurations that appear only during the evolution.

\begin{figure*}[tp]
\centering
\includegraphics[width=\linewidth]{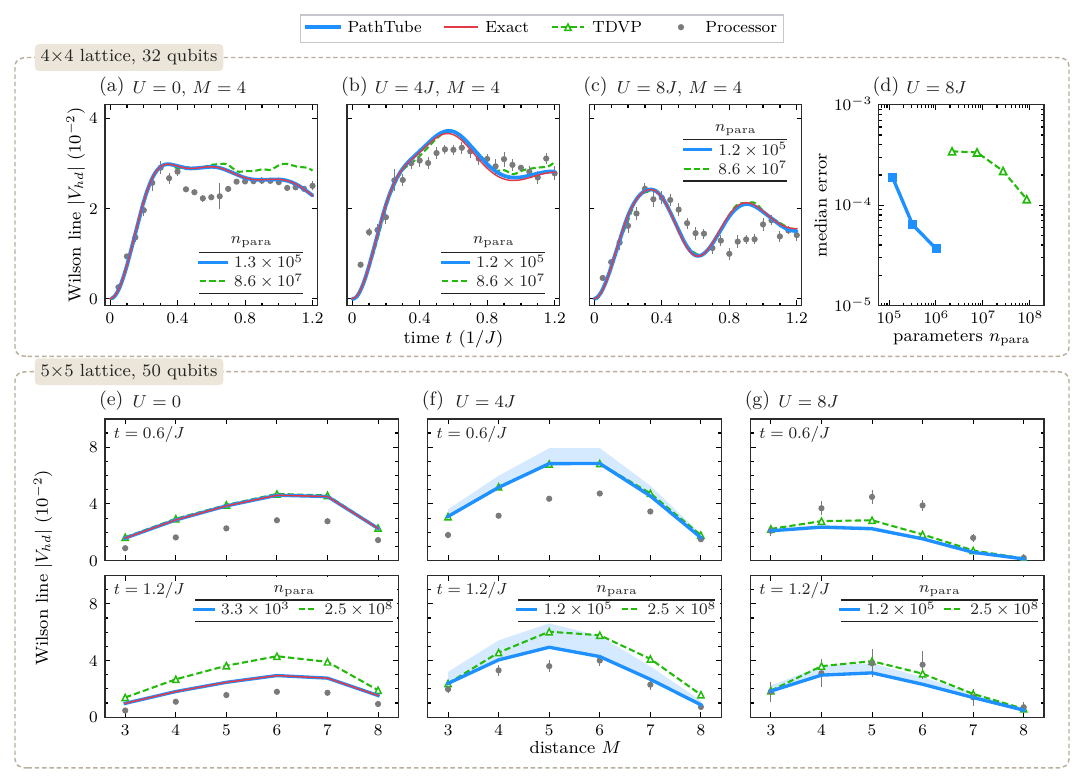}
\caption{\textbf{PathTube and TDVP agree on the Wilson lines with interactions, from which the processor deviates.} The Wilson line $|V_{hd}(M)|$ correlates the spins between a holon and a doublon at distance $M$, after a quench from nearest-neighbor singlets with two holes and one or two unpaired spins. (a--c) On $4\times4$ both methods lie closer to the exact values than the processor does, shown at $M=4$. (d) The median error of PathTube over $M=3$ to $6$ and $t\ge0.6/J$ falls below that of TDVP with more than a hundred times fewer parameters. (e--g) On $5\times5$ with interactions the processor deviates most from both methods at intermediate $M$, seen clearly at $t=0.6/J$, and at $U=0$ PathTube is exact. The blue bands estimate the error PathTube makes by keeping only part of the configurations (Methods). TDVP is our run on $4\times4$ and that of Ref.~\cite{phasecraft72q} on $5\times5$; processor data are from Ref.~\cite{phasecraft72q}, with error bars showing standard errors in (a--c) and the published uncertainties in (e--g).}
\label{fig:wilson}
\end{figure*}

Here too PathTube and TDVP agree, and the processor stands apart. On $4\times4$ both methods lie closer to the exact values than the processor does at every $U$ [Fig.~\ref{fig:wilson}(a--c)], and at $U=8J$ PathTube has the smaller median error with more than a hundred times fewer parameters [Fig.~\ref{fig:wilson}(d)]. On $5\times5$ with interactions, where no exact values are available, the two methods stay close to each other at intermediate distances $M$, where the processor deviates most from both [Fig.~\ref{fig:wilson}(f, g), $t=0.6/J$]. Since the two methods compress the dynamics in different ways, their agreement suggests that the processor deviates from the exact Wilson lines.

\subsection{Out-of-time-order correlators of the quantum-echo experiment}

\begin{figure*}[tp]
\centering
\includegraphics[width=\linewidth]{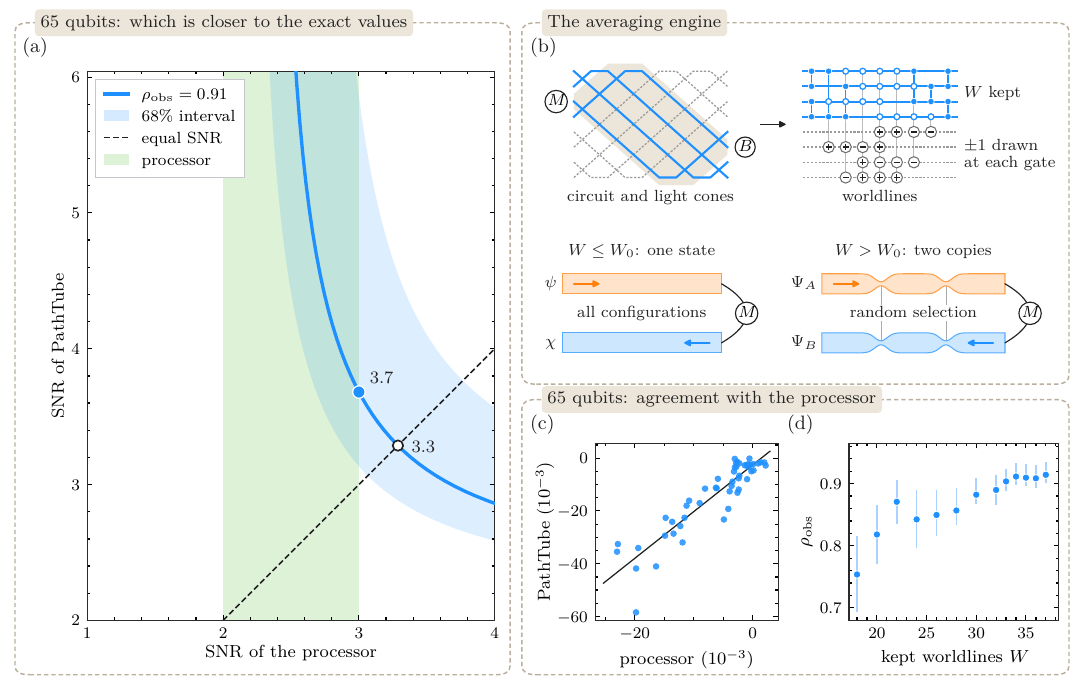}
\caption{\textbf{For independent errors, PathTube is closer to the exact echo correlators than the processor at 65 qubits.} (a) For a processor with a signal-to-noise ratio (SNR) of $2$ to $3$, as estimated by the experiment (green)~\cite{googleEchoes}, PathTube is closer, with an SNR of $3.7$ (filled circle) or higher, and it remains closer up to a processor SNR of $3.3$ (open circle). Curve and band, Eq.~(\ref{eq:snr}) at $\rho_{\rm obs}=0.91$ and its $68\%$ resampling interval. (b) The averaging engine keeps the $W$ worldlines that stay longest inside the light cones of $M$ and $B$ (shaded) and replaces the others by random signs, drawn independently at each gate. Up to $W_0=33$, the most that one graphics processor holds, they are evolved exactly as one state, beyond that as two copies, selected at random at the waists. (c) Over the 50 circuits $C^{(4)}_{\rm off}$ of PathTube ($W=33$) correlates strongly with that of the processor; line, least squares. (d) The Pearson coefficient $\rho_{\rm obs}$ between the two rises as more worldlines are kept and then saturates, so that $33$ of the $65$ are enough. Bars, $68\%$ resampling intervals.}
\label{fig:echo}
\end{figure*}

The quantum-echo experiment poses the opposite problem, because its circuits scramble the state until no small set of configurations holds most of the probability~\cite{googleEchoes}. On 65 qubits the processor runs a random circuit $U$ of two-qubit gates forward, flips three qubits with the butterfly operator $B$, and runs the circuit backward. Two such echoes, separated by a Pauli $Z$ on another qubit, the operator $M$, make up an evolution $\mathcal{U}$, and measuring $M$ at the end gives the second-order out-of-time-order correlator, OTOC$^{(2)}$ or
\begin{equation}
C^{(4)}=\langle\psi_{\rm in}|\,\mathcal{U}^\dagger M\,\mathcal{U}\,|\psi_{\rm in}\rangle,\quad \mathcal{U}=U^\dagger BU\,M\,U^\dagger BU ,
\label{eq:otoc2}
\end{equation}
which probes how the flips have spread. It has the form of Eq.~(\ref{eq:contour}), so the path tube applies directly. With the averaging engine, PathTube comes closer to the exact correlators than the processor at both 40 and 65 qubits, with only a small part of the configurations (Fig.~\ref{fig:echo}). At 40 qubits, where exact values are known, it keeps a few percent of them. At 65 qubits it evolves $2^{33}$ instead of $2^{65}$, about one in four billion, and the comparison assumes that the errors of the processor and the simulation are independent. These results suggest that scrambling alone does not place an experiment beyond classical reach.

At 40 qubits published exact values test the accuracy directly~\cite{googleEchoes}. We compare the off-diagonal part $C^{(4)}_{\rm off}$ of the correlator (Methods), the interference part that the experiment identifies as hard to compute classically. Agreement over circuits is measured, as in the experiment, by the signal-to-noise ratio ${\rm SNR}=1/\sqrt{2(1-\rho)}$, with $\rho$ the Pearson coefficient with the exact values. The averaging engine keeps at random about $30$ billion of the trillion configurations in each of its two copies, and with them PathTube reaches an SNR of $13$, compared with $3.9$ for the processor on the same circuits.

At 65 qubits PathTube and the processor compute the same correlators in entirely different ways, one by following a small part of the configurations and the other by running the circuit itself, and their agreement measures how accurate both are, even though exact values are not available. Their errors have unrelated origins, the approximations of the simulation in one case and noise in the other, and we take them to be independent. The two sets of values are then correlated only through the exact values they share, so the Pearson coefficient between them, $\rho_{\rm obs}$, is the product of their respective coefficients with the exact values, $\rho_{\rm PathTube}$ for ours and $\rho_{\rm dev}$ for the measured ones (Methods),
\begin{equation}
\rho_{\rm obs}=\rho_{\rm PathTube}\,\rho_{\rm dev} .
\label{eq:rho}
\end{equation}
Since $\rho=1-1/(2\,{\rm SNR}^2)$, this relation can be written in terms of the two signal-to-noise ratios and solved for that of PathTube,
\begin{equation}
{\rm SNR}_{\rm PathTube}=\left[2-\frac{2\,\rho_{\rm obs}}{1-1/(2\,{\rm SNR}_{\rm dev}^2)}\right]^{-1/2} .
\label{eq:snr}
\end{equation}
For $C^{(4)}_{\rm off}$ over the 50 circuits we find $\rho_{\rm obs}=0.91$, with a statistical uncertainty range of $0.90$ to $0.93$, calculated as the $68\%$ interval from resampling the circuits [Fig.~\ref{fig:echo}(c)]. With this value, two conclusions follow. First, Eq.~(\ref{eq:snr}) gives our SNR from an estimate of the processor's, which the experiment extrapolates from smaller circuits to be $2$ to $3$~\cite{googleEchoes}. At the upper end of this range we obtain
\begin{equation}
{\rm SNR}_{\rm PathTube}\approx3.7\quad\text{for}\quad{\rm SNR}_{\rm dev}=3 .
\label{eq:snrvalue}
\end{equation}
As the processor's SNR decreases from $3$ to the lower bound given next, ours becomes larger and tends to infinity. Setting the two SNRs equal shows that, given $\rho_{\rm obs}=0.91$, PathTube is closer to the exact values whenever the processor's SNR is below $3.3$ [Fig.~\ref{fig:echo}(a)]. Second, even without an estimate of the processor's SNR, both SNRs have a lower bound, calculated from the correlation $\rho_{\rm obs}$ between the two sets of values. No Pearson coefficient exceeds one, so neither $\rho_{\rm PathTube}$ nor $\rho_{\rm dev}$ can be smaller than their product $\rho_{\rm obs}$ in Eq.~(\ref{eq:rho}), and therefore
\begin{equation}
{\rm SNR}_{\rm PathTube},\,{\rm SNR}_{\rm dev}\ \ge\ \frac{1}{\sqrt{2(1-\rho_{\rm obs})}}=2.36 .
\label{eq:snrbound}
\end{equation}

The 65-qubit values behind this comparison come from evolving 33 of the qubits and averaging over the other 32. The state stored in each qubit hops across the processor like an electron between sites, carried from qubit to qubit by the SWAPs along a fixed path, its worldline, and the evolution kernel moves the basis with it. Since the basis moves with the states, the SWAPs no longer have to be computed, and a gate between the states on worldlines $j$ and $k$ only multiplies each configuration by a phase $e^{i\theta Z_jZ_k}$, with $Z_j,Z_k=\pm1$ the values of the two qubits in that configuration. The single-qubit gates between them, however, turn one configuration into two, so the number of configurations still grows toward $2^{65}$, far too many to evolve, and the averaging engine reduces it. The engine keeps the $W$ worldlines that affect the correlator most, chosen mainly by the time they spend inside the light cones of $B$ and $M$, outside which these operators have no effect [Fig.~\ref{fig:echo}(b)]. For every other worldline $j$ it replaces $Z_j$ by a random sign at each gate, so that a gate shared with a kept worldline $k$ becomes a phase on $k$ alone. What remains is a state of only $W$ qubits, which at $W=33$ fits on a single graphics processor and is evolved exactly, and the correlator is averaged over a few draws of the signs (Methods). The random signs neglect the quantum correlations of the replaced qubits, and keeping more worldlines restores them. The agreement with the processor therefore improves as $W$ grows and saturates around $W=33$, beyond which $\rho_{\rm obs}$ stays between $0.90$ and $0.94$ [Fig.~\ref{fig:echo}(d)]. At $W=33$ all 50 circuits together take only $2.8$ A100 GPU-hours. Tensor networks contracted by belief propagation do not reach these circuits~\cite{bermejoTNBP2026}, and earlier algorithms for such correlators were designed for one-dimensional circuits~\cite{liuOTOC2026,meleOTOC2026,lewisOTOC2026,suchslandLocalInterference2026}.

\section{Discussion}

Whether a quantum simulation lies beyond classical reach is usually judged by the number of qubits and the entanglement of their state. Yet for the two experiments studied here, at opposite extremes of path spreading, the measured value can be calculated at their present sizes and circuit depths from only the paths that contribute to it, which suggests judging classical reach by these paths rather than by the full state. A quantum state can be far too complex to store, while the question we ask of it can still be answered classically.

Finding what matters in an exponentially large space is an aim shared by many methods that have developed separately. Path integrals~\cite{feynmanHibbs,kamenevBook2023}, influence functionals~\cite{feynmanVernon1963,caldeiraLeggett1983,leroseInfluence2021}, real-time Monte Carlo~\cite{cohenInchworm2015} and path sums for quantum circuits~\cite{aaronsonChen2017,markovSFA2020} work with the paths themselves, time-dependent orbitals~\cite{meyerMCTDH1990,caillatMCTDHF2005,satoTDCASSCF2013,krumnowBarrier2019} and variational states~\cite{carleoTroyer2017,schmittHeyl2020} adapt the description to the state as it evolves, the selection of configurations for ground states~\cite{huronCIPSI1973,holmesHCI2016,tubmanASCI2016,trimci2026,zhangCOO2026,zhangCVQE2025} and real-time dynamics~\cite{schriberTDACI2019} keeps its most important components, and stochastic methods~\cite{boothFCIQMC2009,limWeareFRI2017,greeneFRI2019,gutherRealTime2018,rudolphRandomizedPropagation2026} keep random ones and average over them. PathTube unites these scattered ideas in a single method that can be applied to many problems of time evolution, including those studied in recent experiments~\cite{hartnettHubbard1D2026,johnNonAbelian2026,tsuiSpinons2026,precisionFloquet2026,geimAnalogDigital2026,gharibyanHeliosOTOC2026}.

An additional finding of this work is that the accuracy of an experiment can be bounded from its correlation with a classical simulation, even where exact values are unavailable. When the errors of the two are independent, as is often the case because one comes from noise in the device and the other from the compression in the simulation, this correlation cannot exceed the correlation of either with the exact values, and so it sets a lower bound on the accuracy of both. As we showed above for the 65-qubit experiment, the correlation of $0.91$ between PathTube and the processor gives the processor a signal-to-noise ratio of at least $2.3$. The more accurate the simulation, the closer this bound comes to the true accuracy of the processor, so that every advance in classical simulation also provides a sharper test of quantum processors and a guide to improving them.

The picture of paths also shows where quantum computers can surpass classical ones. The two experiments can still be simulated classically because most of their paths can be left out, either because they contribute little or because the errors of leaving them out largely cancel. Quantum computers, which follow all paths at once, become necessary when the paths that cannot be left out are more than a classical computer can handle. The observables traditionally studied in physics often forget microscopic details, as the renormalization group teaches~\cite{wilsonRG1975,fisherRG1998}, so that many paths can be averaged over and their values may stay within classical reach even for large systems~\cite{rakovszkyDAOE2022}. A quantum algorithm works in the opposite way, arranging the interference so that the answer to a hard problem emerges clearly from more paths than a classical computer can hold~\cite{shorFactoring1997,childsAlgorithms2010}. It remains open how to find and measure such observables on near-term quantum processors, both in computation, where each would give a new quantum algorithm, and in nature, where they may reveal new physics, from transport in strange metals~\cite{phillipsStrangeMetals2022} and light-induced superconductivity~\cite{faustiLightSC2011} to information scrambling in black holes~\cite{haydenPreskill2007,maldacenaChaos2016}.

\emph{Note added.} After we obtained our 65-qubit values, two independent works that simulate the same circuits with related classical approaches were posted on arXiv~\cite{cardenesRQR2026,bermejoCCSOTOC2026}.

\section{Methods}

\subsection{Evolution kernel}
The Hubbard Hamiltonian is $H=K+U\sum_i n_{i\uparrow}n_{i\downarrow}$, where $K=\sum_{\mu\nu}h_{\mu\nu}c_\mu^\dagger c_\nu$ is the hopping between the site spin-orbitals $\mu$ and $\nu$, with hopping matrix $h$, and $n_{i\sigma}$ is the occupation of site $i$ by spin $\sigma$. In the orbital unit the state is $\sum_d\psi_d|D_d\rangle$, where a configuration $d$ lists the occupied orbitals of the frame and $D_d$ is their Slater determinant. In the moving frame each orbital $q$ is a superposition of the site orbitals, $a_q^\dagger(t)=\sum_\mu C_{\mu q}(t)\,c_\mu^\dagger$, whose coefficients $C_{\mu q}(t)$ change with time as the frame moves. A step $\Delta t$ applies half of the hopping, then the interaction, then the other half of the hopping~\cite{strang1968},
\begin{equation}
\begin{aligned}
e^{-iH\Delta t}&\approx e^{-iK\Delta t/2}\Big(\prod_iV_i\Big)\,e^{-iK\Delta t/2},\\
V_i&=e^{-iU\Delta t\,n_{i\uparrow}n_{i\downarrow}}=1+(e^{-iU\Delta t}-1)\,n_{i\uparrow}n_{i\downarrow} .
\end{aligned}
\label{eq:split}
\end{equation}
The two hopping factors only move the frame, each by $C\to e^{-ih\Delta t/2}C$, and add no configurations. The factor $V_i$ is the interaction on site $i$. It would leave a configuration of site orbitals unchanged up to a phase. A site orbital, however, is a superposition of several frame orbitals, so in the frame the occupation $n_{i\sigma}$ contains terms $a_q^\dagger a_{q'}$ that move an electron from one frame orbital to another, and $V_i$ turns one configuration into a superposition of many. At the end of every step we therefore choose a new frame in which the state is again concentrated on few configurations. Its orbitals are the natural orbitals, the eigenvectors of the one-body density matrix of each spin, and the amplitudes are transformed to the new frame. Finally, we rotate the mostly occupied natural orbitals among themselves, and the nearly empty ones among themselves, so that the frame changes smoothly from one step to the next and its orbitals stay localized in space~\cite{pipekmezey}.

In the plaquette unit the lattice is divided into blocks $P$, and the state is
\begin{equation}
|\psi(t)\rangle=\sum_d\psi_d(t)\,\bigotimes_P|\phi^P_{d_P}(t)\rangle ,
\label{eq:plaquette}
\end{equation}
where a configuration $d$ assigns to every block $P$ one of its many-body states $|\phi^P_{d_P}\rangle$. The blocks are $2\times2$ plaquettes, completed by blocks of other shapes where plaquettes alone cannot cover the lattice. The states $|\phi^P_{d_P}(t)\rangle$ are the frame, and for each block they are the eigenvectors of its reduced density matrix. Hopping between blocks turns one configuration into many and can no longer be absorbed by moving the frame, so each step applies hopping and interaction together. It then expresses the state in the eigenvectors of the new reduced density matrices, which concentrate it again on few configurations.

\subsection{Fermi--Hubbard quenches}
The quenches follow Ref.~\cite{phasecraft72q}, on square lattices with open boundaries and without flux, up to $T=1.2/J$. The staggered magnetization starts from a N\'eel state with a hole at the center, and the Wilson lines from a state of nearest-neighbor singlets with two holes and the remaining spins unpaired, one up and one down on $4\times4$ and one up on $5\times5$. The time step is $0.01/J$ in the orbital unit and $0.02/J$ in the plaquette unit.

The two correlators of Fig.~\ref{fig:classical}(c, d) are computed in the orbital unit, and for them all methods use steps of $0.04/J$ with a more accurate, fourth-order splitting. The first-order one, $\|[W(t),V]\,|\psi_{\rm in}\rangle\|^2$, is the squared norm of the difference between the states $W(t)V|\psi_{\rm in}\rangle$ and $VW(t)|\psi_{\rm in}\rangle$. We evolve both in one common frame, so that they can be subtracted amplitude by amplitude, and select the configurations with $w=3$ in Eq.~(\ref{eq:score}). For all other quantities the second part of the score suffices, and $w=0$. The second-order correlator is Eq.~(\ref{eq:otoc2}) with the circuit replaced by $e^{-iHt}$.

The selection by the tracking engine removes some probability, so the squared norm $Z^2$ of the kept state falls below one. We report the expectation value in the kept state as it is, $Z^2\langle O\rangle_{\rm norm}$, with $\langle O\rangle_{\rm norm}$ the value in the normalized state. For the two correlators we divide out only the probability removed by the selection, because the operators $S^z$ in them are not unitary and change the norm as well.

\subsection{Linked-cluster expansion}
With interactions, the number of configurations needed grows exponentially with the size of the lattice, and for the whole $5\times5$ and $6\times6$ lattices it is too large to follow the staggered magnetization up to $T$. The staggered magnetization is, however, a sum over sites, and up to $T$ the value at each site is set by the few lattice spacings around it. We can therefore obtain it from smaller windows, which need far fewer configurations. For a rectangular window $R$ of the lattice, let
\begin{equation}
S_R=\sum_{i\in R}(-1)^{x_i+y_i}\,\langle n_{i\uparrow}-n_{i\downarrow}\rangle_R
\label{eq:window}
\end{equation}
be the staggered magnetization summed over its sites, where $(x_i,y_i)$ are the coordinates of site $i$ and $\langle\cdot\rangle_R$ is the expectation value when the window evolves alone, from the initial state restricted to it. We decompose $S_R$ into a contribution $S^{\rm c}_R$ of the window as a whole and those of all smaller windows $R'$ inside it,
\begin{equation}
S_R=S^{\rm c}_R+\sum_{R'\subsetneq R}S^{\rm c}_{R'} ,
\label{eq:decompose}
\end{equation}
which determines the contributions one after another, starting from the smallest windows. A single site $i$ contributes its own value, $S^{\rm c}_i=S_i$. Two neighboring sites $i$ and $j$ contribute $S^{\rm c}_{ij}=S_{ij}-S_i-S_j$, the change caused by hopping between them, and so on for larger windows. The contribution of a window vanishes if the window can be divided into two smaller windows that do not affect each other, hence the name linked-cluster expansion. Applied to the whole lattice of $N$ sites, Eq.~(\ref{eq:decompose}) gives its staggered magnetization per site,
\begin{equation}
M_s=\frac{1}{N}\sum_{R}S^{\rm c}_R ,
\label{eq:lce}
\end{equation}
which is exact when $R$ runs over all windows at all positions, from single sites to the whole lattice. Large windows can be left out, because $S^{\rm c}_R$ stays small until correlations have spread across the whole of $R$.

The exact curves use exactly evolved windows with sides of up to four sites, and at $U=4J$ also those of $4\times5$. Leaving out the largest windows changes the magnetization per site by at most $0.005$, which shows that the sum has converged. On the $4\times4$ lattice, where the exact result is known, leaving out the largest window changes it by less than $5\times10^{-4}$ at $U=8J$. PathTube uses windows with sides of up to four sites. Its curves deviate from the exact ones by at most $0.002$ at $U=8J$ and $0.03$ at $4J$, where the deviation of TDVP is similar.

\subsection{Wilson line}
Following Ref.~\cite{phasecraft72q}, for every site configuration we sum $S^z_kS^z_l$ over the neighboring sites $k,l$ along a shortest path between a holon and a doublon, and average over all shortest paths and all pairs at distance $M$. A configuration without such a pair counts as zero, and $V_{hd}(M)$ is the expectation value of this average. On $4\times4$ we sum over all site configurations, and on $5\times5$ over at least $10^5$ of them, drawn with their probability in the state.

At $U=0$ the initial singlets are a sum of Slater determinants, each of which remains a single configuration in the moving frame, so PathTube is exact. With interactions we use the plaquette unit with $m=10^5$, and tripling $m$ on $5\times5$ at $U=8J$ moves the values by less than $0.002$. The bands of Fig.~\ref{fig:wilson} reach from $Z^2\langle O\rangle_{\rm norm}$ (line) to $\langle O\rangle_{\rm norm}$, so they widen as more probability is left out. On $4\times4$, where exact values are known, the mean error of the line is below the mean width of the band.

\subsection{Quantum-echo circuits}
The butterfly operator $B$ is a product of Pauli $X$ on three qubits in the 65-qubit circuits and a Pauli $X$ on one qubit in the 40-qubit circuits. To isolate the interference part of the correlator, the experiment~\cite{googleEchoes} also runs the circuits with random Pauli strings inserted at one layer. We cut the circuit at this layer into a first and a second part, $U=U_{\rm II}U_{\rm I}$, and denote by $Q_k$ the string inserted in echo $k=1,2$, with $Q_k=1$ when none is inserted. Seen from the cut, the initial state is $\phi_0=U_{\rm I}|\psi_{\rm in}\rangle$, the butterfly operator of echo $k$ is $\mathcal{B}_k=Q_kU_{\rm II}^\dagger BU_{\rm II}Q_k$, and the measured operator is $\mathcal{M}=U_{\rm I}MU_{\rm I}^\dagger$. Equation~(\ref{eq:otoc2}) then reads
\begin{equation}
C^{(4)}=\langle\Phi|\mathcal{M}|\Phi\rangle,\quad \Phi=\mathcal{B}_2\,\mathcal{M}\,\mathcal{B}_1\,\phi_0 .
\label{eq:echocut}
\end{equation}
Averaging over random strings removes the interference. The interference part, $C^{(4)}_{\rm off}$, is therefore the value of $C^{(4)}$ without strings minus its average over random strings. We average over two pairs $(Q_1,Q_2)$ and the experiment over twenty, which changes the statistical error of the average but not its mean.

\subsection{Averaging engine at 40 qubits}
Gates outside the light cones cancel, so $\mathcal{B}_k$ and $\mathcal{M}$ each act on only $30$ of the $40$ qubits. The state then splits into blocks of $2^{30}$ amplitudes, one for each configuration of the other ten qubits, and each block fits on one graphics processor and is evolved exactly. The two sets of $30$ qubits differ, however, so between $\mathcal{B}_k$ and $\mathcal{M}$ all $2^{40}$ amplitudes have to be regrouped into new blocks, which are too many to store. Configurations are therefore left out there, but only before and after $\mathcal{B}_2$, at the two waists of Fig.~\ref{fig:echo}(b). The averaging engine selects them at random, independently in two copies $\Phi_A$ and $\Phi_B$, and the correlator is $\langle\Phi_A|\mathcal{M}|\Phi_B\rangle$.

The noise that remains comes from the overlap of the errors of the two copies. These errors are independent random vectors, which are nearly orthogonal in a space of $2^n$ dimensions, so at a fixed kept fraction $f$ the noise falls as the number $n$ of qubits grows. For random states we estimate it as $[\pi/(4f)]^2\,2^{-n/2}$, and the noise we measure from 31 to 40 qubits is $0.5$ to $0.7$ times this estimate. At 40 qubits, with $f=0.0256$, the estimate is $9\times10^{-4}$, about ten times smaller than the variation of $C^{(4)}_{\rm off}$ between circuits.

\subsection{Averaging engine at 65 qubits}
At 65 qubits only $W$ of the worldlines are kept, and the others act on them through random signs. A gate between a kept worldline $k$ and a replaced one $j$ multiplies each configuration by $e^{i\theta Z_jZ_k}$, where we replace $Z_j$ by $+1$ or $-1$ with equal probability. Each gate draws its own sign and uses the same one in all forward and backward passes, so that the backward evolution still undoes the forward one. Gates between two replaced worldlines are left out.

The kept worldlines are chosen by their effect on the correlator. We start from those that spend the most layers inside the light cones of $M$ and $B$, and exchange a few of them according to how much $C^{(4)}_{\rm off}$ changes on eight of the circuits when a worldline is removed or added. Larger sets add further worldlines, chosen so that few gates connect the kept qubits to the others, and smaller sets leave out those with the least effect.

Up to $W=33$ the state of the kept worldlines is evolved exactly. Larger sets are evolved as two copies, as at 40 qubits, each keeping $3\%$ to $6\%$ of the configurations at the waists. At $W=33$, where both ways are possible, their values agree with a Pearson coefficient of $0.9995$. The values at $W=33$ average four draws of the signs, and the other points of Fig.~\ref{fig:echo}(d) four to sixteen.

\subsection{Accuracy from the agreement with the processor}
Here we derive Eq.~(\ref{eq:rho}). Let $x$ be the exact value of $C^{(4)}_{\rm off}$ for a circuit. We write our value as $s_{\rm PathTube}(x+\epsilon_{\rm PathTube})$ and the measured one as $s_{\rm dev}(x+\epsilon_{\rm dev})$, where the positive factors $s$ are the same for all circuits and the errors $\epsilon$ vary from circuit to circuit. Any part of an error that is proportional to $x$ can be absorbed into $s$, so both errors are uncorrelated with $x$. We assume that they are also uncorrelated with each other, because ours come from the replaced worldlines and those of the processor from its noise. The covariance of the two sets of values then contains only the variance $\sigma_x^2$ of the exact values,
\begin{equation}
{\rm cov}=s_{\rm PathTube}\,s_{\rm dev}\,\sigma_x^2 .
\label{eq:cov}
\end{equation}
Dividing it by the standard deviations of the two sets, $s_{\rm PathTube}\,\sigma_{x+\epsilon_{\rm PathTube}}$ and $s_{\rm dev}\,\sigma_{x+\epsilon_{\rm dev}}$, gives the Pearson coefficient $\rho_{\rm obs}$. The factors $s$ cancel, and what remains is the product of $\rho_{\rm PathTube}=\sigma_x/\sigma_{x+\epsilon_{\rm PathTube}}$ and $\rho_{\rm dev}=\sigma_x/\sigma_{x+\epsilon_{\rm dev}}$, the Pearson coefficients of the two sets with the exact values.

\subsection{Reference data and other methods}
Exact values on lattices of up to $4\times5$ sites come from evolving the full state vector. For the staggered magnetization, the processor data and the TDVP values are those released with Ref.~\cite{phasecraft72q}. For the Wilson lines on $4\times4$ we apply the error mitigation of Ref.~\cite{phasecraft72q} to the released shots of the processor, and for those on $5\times5$ we read the processor and TDVP values from the figure published there. For the echo circuits, the exact values at 40 qubits and the measured values at 65 qubits are those of Ref.~\cite{googleEchoes}.

The remaining calculations with other methods are our own. Two-site TDVP, run with TeNPy~\cite{tenpy}, covers the correlators of Fig.~\ref{fig:classical}(c, d) and the $4\times4$ Wilson lines, the latter with bond dimensions up to $2048$. Pauli propagation uses PauliPropagation.jl~\cite{paulipropagation} and Majorana propagation the published package~\cite{majoranapropagation}, and both keep the strings with the largest coefficients.

To compare the methods at equal storage, we count the complex numbers that each of them stores, $n_{\rm para}$. For PathTube these are the $m$ amplitudes and the entries of the frame, for TDVP the entries of the tensors, and for Pauli and Majorana propagation the coefficients of the kept strings.

\section*{Data Availability}
The 65-qubit echo values are included in the PathTube repository, and the other PathTube data can be reproduced with the code there. The processor data are from Refs.~\cite{phasecraft72q,googleEchoes}.

\section*{Code Availability}
PathTube is available at \url{https://github.com/hao-zhang-quantum/PathTube}, and version 0.1.0 is archived on Zenodo~\cite{pathtubeCode2026}.

\section*{Acknowledgements}
This work was supported by the National Science Foundation through CAREER Grant No.~2543065, and by the U.S. Department of Energy, Office of Science, National Quantum Information Science Research Centers. We gratefully acknowledge computing resources provided by the Center for High Throughput Computing (CHTC) at UW--Madison. This research used resources of the National Energy Research Scientific Computing Center (NERSC), a U.S. Department of Energy Office of Science User Facility located at Lawrence Berkeley National Laboratory, operated under Contract No.~DE-AC02-05CH11231, using NERSC award \mbox{DDR-ERCAP0038965}. The authors used AI tools to assist with manuscript drafting and editing, literature searches, writing of code, and review of mathematical derivations. The authors reviewed and revised the resulting material and take responsibility for the final manuscript.

\bibliography{references}

\end{document}